\PassOptionsToPackage{unicode}{hyperref}
\PassOptionsToPackage{hyphens}{url}
\documentclass[
  11pt,
]{article}
\usepackage{amsmath,amssymb}
\usepackage{iftex}
\ifPDFTeX
  \usepackage[T1]{fontenc}
  \usepackage[utf8]{inputenc}
  \usepackage{textcomp} 
\else 
  \usepackage{unicode-math} 
  \defaultfontfeatures{Scale=MatchLowercase}
  \defaultfontfeatures[\rmfamily]{Ligatures=TeX,Scale=1}
\fi
\usepackage{lmodern}
\ifPDFTeX\else
\fi
\IfFileExists{upquote.sty}{\usepackage{upquote}}{}
\IfFileExists{microtype.sty}{
  \usepackage[]{microtype}
  \UseMicrotypeSet[protrusion]{basicmath} 
}{}
\makeatletter
\@ifundefined{KOMAClassName}{
  \IfFileExists{parskip.sty}{%
    \usepackage{parskip}
  }{
    \setlength{\parindent}{0pt}
    \setlength{\parskip}{6pt plus 2pt minus 1pt}}
}{
  \KOMAoptions{parskip=half}}
\makeatother
\usepackage{xcolor}
\usepackage[letterpaper,margin=0.83in]{geometry}
\usepackage{float,caption,placeins}
\usepackage{longtable,booktabs,array}
\usepackage{calc} 
\usepackage{etoolbox}
\makeatletter
\patchcmd\longtable{\par}{\if@noskipsec\mbox{}\fi\par}{}{}
\makeatother
\IfFileExists{footnotehyper.sty}{\usepackage{footnotehyper}}{\usepackage{footnote}}
\makesavenoteenv{longtable}
\usepackage{graphicx}
\makeatletter
\def\maxwidth{\ifdim\Gin@nat@width>\linewidth\linewidth\else\Gin@nat@width\fi}
\def\maxheight{\ifdim\Gin@nat@height>\textheight\textheight\else\Gin@nat@height\fi}
\makeatother
\setkeys{Gin}{width=\maxwidth,height=\maxheight,keepaspectratio}
\makeatletter
\def\fps@figure{htbp}
\makeatother
\providecommand{\tightlist}{%
  \setlength{\itemsep}{0pt}\setlength{\parskip}{0pt}}
\ifLuaTeX
  \usepackage{selnolig}  
\fi
\usepackage{bookmark}
\IfFileExists{xurl.sty}{\usepackage{xurl}}{} 
\hypersetup{
  pdftitle={Equal Entropy, Unequal Memory: Decision Compatibility and an Exact Random-Access Counterexample},
  pdfauthor={Guoqiang Ren},
  hidelinks,
  pdfcreator={pdfLaTeX}}

\title{Equal Entropy, Unequal Memory: Decision Compatibility and an
Exact Random-Access Counterexample}
\author{Guoqiang Ren\\[3pt]\small Swinburne College, Shandong University of Science and Technology, Jinan, People's Republic of China\\ \small Jinan Key Laboratory of Cloud-Edge Collaborative Intelligence Technology Research, Shandong University of Science and Technology, Jinan 250031, China}
\date{}

\begin{document}
\begin{center}
{\LARGE\bfseries Equal Entropy, Unequal Memory: Decision Compatibility and an Exact Random-Access Counterexample\par}
\vspace{8pt}
{\large Guoqiang Ren\textsuperscript{1,2}\par}
\vspace{3pt}
{\small \textsuperscript{1}Swinburne College, Shandong University of Science and Technology, Jinan, People's Republic of China\par}
{\small \textsuperscript{2}Jinan Key Laboratory of Cloud-Edge Collaborative Intelligence Technology Research, Shandong University of Science and Technology, Jinan 250031, China\par}
{\small Corresponding author: \href{mailto:renguoqiang@sdust.edu.cn}{\nolinkurl{renguoqiang@sdust.edu.cn}}\par}
{\small\itshape Preprint (not peer reviewed)\par}
\end{center}
\vspace{4pt}

\section*{Abstract}

We study whether conditional entropy determines the finite,
fixed-length memory needed to attain a specified decision risk.
Embedding established regular hypergraph constructions in strictly
positive, doubly stochastic two-level transition matrices gives
channels with identical row and column probability multisets and equal
Shannon capacity. Nevertheless, their optimal memory budgets differ.
We derive exact finite-menu risk curves: for \(n=6\times2^q\) states,
the two constructions require \(q+1\) and \(q+2\) bits, respectively,
through an explicit range of regret tolerances in this class.
For a four-bit random-access problem with a fixed three-bit archive,
we prove that four canonical reconstruction sets suffice for every
conditional posterior. This exact exclusion-cost realization separates
irreducible historical uncertainty from compression regret. At age two,
two four-state processes with matching conditional entropy yield
optimal one-bit excess errors of 0.4525 and 0.5500 percentage points.
Their minimum memory budgets at a tolerance of 0.5 percentage points
are one and two bits, respectively. Independent exhaustive computation
reproduces all 96 analytical conditions. A fixed-seed replay of 24 paired simulation batches reproduces the
archived records, consistent with the predicted one-bit risk difference. The examples identify how
decision compatibility, rather than posterior entropy alone, can
determine finite task-specific memory requirements.

\textbf{Keywords:} statistical decision theory; task-oriented
compression; fixed-length memory; random-access coding; conditional
entropy; Bayes risk.

\section{Introduction}\label{introduction}

Decision makers often retain a compact record of historical observations
before later information or a specific query becomes available. The
record may select a downstream rule that operates on new data without
reconstructing the historical state itself. Histories need not have
identical posterior distributions to share an optimal rule; what matters
is whether the admissible decisions achieve comparable risks under those
distributions.

Entropy measures uncertainty in the posterior but does not specify the
loss-minimizing action. Nor does it identify histories for which one
action is optimal. We constrain the number of stored labels and evaluate
the resulting representation by the expected loss of the downstream
decision.

For a fixed decision problem, two source laws can agree in much more than
entropy while requiring different representation budgets. Equality of the
probability multisets in each conditional row leaves their arrangement
across current-state coordinates unspecified. Independent permutations
of different rows can change which histories admit a common
conditionally optimal action, whereas one common relabeling of all
coordinates (and the corresponding actions) cannot change the
optimization problem. The arrangement across rows therefore matters for decision compatibility.

The problem is to minimize the fixed-length historical memory subject
to a specified decision risk. The increase in risk relative to the
full-history decision measures the compression penalty. A comparison
with the current-state oracle also accounts for uncertainty that
persists even with complete historical information.

The established zero-regret covering principle provides the starting
point. The results concern three aspects of the finite-memory problem:

\begin{enumerate}
\def\labelenumi{\arabic{enumi}.}
\tightlist
\item
  \textbf{Equal-entropy finite-memory separation.} We embed known
  extremal incidence patterns in positive doubly stochastic channels
  with matching row and column probability multisets and channel
  capacity, but different decision compatibility.
\item
  \textbf{Exact finite-menu risk curves.} For the two-level channel
  family, we determine the optimal risk at every menu size and the
  explicit tolerance range separating minimum memory budgets.
\item
  \textbf{Exact random-access reduction.} For a four-bit conditional
  mixture and a fixed three-bit archive, we prove that four canonical
  sets attain the optimum for every conditional posterior. The resulting
  affine exclusion-cost formula separates irreducible historical
  uncertainty from compression regret and yields a stable age-dependent
  counterexample to entropy-based memory sufficiency.
\end{enumerate}

We verify all 96 analytical conditions by partition enumeration, cross-check
60 conditions via labeled assignments, and analyze the 24 paired simulation
batches.

Section 2 locates these contributions relative to statistical decisions,
zero-distortion coding, extremal hypergraphs and biased random access.
Section 3 develops the finite characterization and channel construction;
Sections 4--6 derive the coding realization and age-indexed separation.
Section 7 reports numerical verification, followed by discussion and
conclusions.

\section{Related work}\label{related-work}

\subsection{Decision relevance and
quantization}\label{decision-relevance-and-quantization}

The decision value of an observation depends on the risks attainable
with it, as formalized by Blackwell's comparison of experiments
\cite{blackwell}. In binary experiments, Reid and Williamson \cite{reid}
connect these risks with information measures and divergences.
Excess risk also characterizes statistical transformations in Györfi,
Linder and Walk \cite{gyorfi}. A particularly relevant quantization
problem is that of Varshney and Varshney \cite{varshney08}: prior
distributions are quantized for hypothesis testing using a Bayes-risk
distortion related to Bregman divergences \cite{varshney11}.
Recovery of Bayes-optimal actions from representation fibers, even
when the optimum is nonunique, is treated by Sevetlidis
\cite{sevetlidis} (Proposition A.2). Here the quantity of interest is
the cardinality of an action menu attaining a prescribed risk when
the posterior multisets are held fixed.

Dubois and H\"ullermeier \cite{dubois07} study relative dispersion
through a partial ordering on probability measures rather than a single
entropy value. Arias-Nicol\'as et al.~\cite{arias09} investigate
the sensitivity of optimal decisions to classes of priors or convex
losses using relative posterior loss. Even when the finite probability law and loss are specified, the
number of rules that a historical representation must support remains
a separate question.

A related problem in decision-theoretic rough sets is identifying which
observed attributes can be omitted without losing a prescribed decision
property \cite{yao08}. Ji et al.~\cite{ji23} combine decision-relevant
information from fuzzy rough approximations in an entropy-based
attribute-reduction criterion. Attribute selection restricts the representation to subsets of the
observed attributes. Our counterexamples instead permit arbitrary
finite labels of a given history, with label cardinality determined
by an explicit expected-loss constraint and fixed posterior multisets.

Value-directed compression of partially observed decision processes
\cite{poupart} and approximate information-state methods \cite{subramanian} address
compressed representations for sequential decisions. The present
analysis resolves a one-shot cardinality question at a specified
observation age; the age-indexed model supplies a family of these
problems.

\subsection{Coding with side information and functional
compression}\label{coding-with-side-information-and-functional-compression}

Slepian and Wolf \cite{slepian} establish the asymptotic lossless rate region
for correlated sources and Wyner and Ziv \cite{wyner} characterize lossy
coding with correlated decoder side information. Nonasymptotic noisy
source coding \cite{kostina} analyzes the penalty induced by observing the
source indirectly. Witsenhausen \cite{witsenhausen} connects fixed-length
zero-error side-information coding with graph coloring, and Doshi et
al.~\cite{doshi} use characteristic graphs in functional compression. Misra,
Goyal and Varshney \cite{misra} design high-resolution distributed scalar
quantizers to reduce the distortion of a computed function, rather than
that of the individual sources.

Tuncel et al. \cite{tuncel} relate scalar zero-error codes
under a maximum-distortion constraint to graph covers. Applied to
the nonnegative conditional regret
\(d(o,a)=c(o,a)-\min_{a'}c(o,a')\), the zero-distortion covering
principle yields our finite saturation criterion. Positive mass at each historical state makes zero expected regret
equivalent to zero regret at every such state.

Henning and Yeo \cite{henning08,henning24} study transversals of regular
uniform hypergraphs, including the extremal family \(Q_{3,i}\).
Our six-state Y incidence pattern is isomorphic to their \(Q_{3,2}\).
Using their structure and bound, we embed the incidence patterns
in channels with fixed row and column multisets and derive the
finite-budget risk curves.

Task-based quantization \cite{shlezinger} also treats finite-resolution
encoding for inference. In our random-access problem, the historical
encoder selects a rule used by the vector encoder, which must encode
before the query is available.

\subsection{Random access and task-oriented information
retention}\label{random-access-and-task-oriented-information-retention}

Random-access codes formalize compression when the requested bit is
revealed only at decoding. The correlated-input examples of Tavakoli
et al.~\cite{tavakoli} and the biased-input/query framework of Alves
et al.~\cite{alves} establish that nonuniformity and correlation affect
the optimal coding strategy. Kondo et al.~\cite{kondo} give geometric
characterizations and optimal classical constructions for uniform
criteria, including nearest-Hamming-distance reconstruction sets.
In particular, the uniform four-to-three component has the familiar
success probability \(7/8\).

For the specified state-dependent mixture studied here, the shared
historical label selects among at most \(2^b\) codebooks. An appropriate
choice among four canonical codebook types attains both component
lower bounds, yielding an exact exclusion-cost formula.
Furutanpey and Bunte \cite{furutanpey} analyze task scope, available
observations, loss tolerances and minimum information rates.
With the task and architecture fixed, our resource measure is
one-shot label cardinality, not a mutual-information rate.

\section{A finite decision-compatibility
characterization}\label{a-finite-decision-compatibility-characterization}

\subsection{Model and optimal action
menus}\label{model-and-optimal-action-menus}

Let \(O\) have a finite support \(\mathcal O\) with mass \(w_o>0\). Let
\(\mathcal A\) be a nonempty finite set of actions, where an action may
denote an entire fixed downstream rule, including a rule that uses
information obtained later. Write \(c(o,a)\) for the conditional
finite expected loss given \(O=o\) if rule \(a\) is selected. For a
representation of at most \(b\) fixed-length bits, the rule may depend
on the historical state only through the representation. In particular,
labels select at most \(2^b\) rules.

Define the full-history risk \(R_*=\sum_{o\in\mathcal O} w_o c_o^*\),
where \(c_o^*=\min_{a\in\mathcal A}c(o,a)\). For a nonempty set of rules
\(C\subseteq\mathcal A\) define its compression regret

\begin{equation}
D(C)=\sum_{o\in\mathcal O}w_o\bigl[\min_{a\in C}c(o,a)-c_o^*\bigr].
\end{equation}

Define the optimal compression regret at menu size \(m\) by

\begin{equation}
D_m=\min_{\substack{C\subseteq\mathcal A\\1\le\lvert C\rvert\le m}}D(C).
\end{equation}

Then \(R_b=R_*+D_{2^b}\) denotes the minimum risk with \(b\) bits. This exact one-shot relation follows by assigning each history to the
minimum-cost rule in the menu; conversely, any encoder--decoder pair
induces such a menu. Randomization cannot improve the optimum because
fixing the independent randomness yields deterministic schemes whose
average risk is the randomized risk.

\subsection{A necessary and sufficient saturation
criterion}\label{a-necessary-and-sufficient-saturation-criterion}

For each historical value define the set of optimal rules\nopagebreak
\begin{equation}
M_o=\{a\in\mathcal A:c(o,a)=c_o^*\}.
\end{equation}

The family \((M_o)_{o\in\mathcal O}\) can be viewed as a hypergraph on
\(\mathcal A\). Define its transversal (hitting) number \(\tau\) as the
minimum cardinality of a rule set intersecting every \(M_o\).

\textbf{Theorem 1 (finite memory saturation; zero-regret covering).} The full-history risk is
attainable with \(b\) bits if and only if \(2^b\ge\tau\). In particular
the minimum number of bits attaining \(R_*\) is
\(\lceil\log_2\tau\rceil\).

\textbf{Proof.} Every term of \(D(C)\) is nonnegative. Since all
\(w_o>0\), \(D(C)=0\) exactly when \(\min_{a\in C}c(o,a)=c_o^*\) for
every \(o\). This is equivalent to \(C\cap M_o\ne\varnothing\) for every
\(o\). Such a set with at most \(2^b\) rules exists precisely when
\(2^b\ge\tau\). The logarithmic expression follows. \(\square\)

This is the zero-regret covering principle discussed in Section 2.2,
stated for the finite action-menu model. For a quantitative extension,
suppose at least one nonoptimal history-rule pair exists. Define

\begin{equation}
\delta=\min_{o,a:\,a\notin M_o}\big[c(o,a)-c_o^*\big]>0,
\end{equation}

and \(\Delta=\max_{o,a}[c(o,a)-c_o^*]\). Let the uncovered probability
mass and its minimum at menu size \(m\) be

\begin{equation}
u(C)=\sum_{\substack{o\in\mathcal O\\ C\cap M_o=\varnothing}}w_o,
\qquad U_m=\min_{\substack{C\subseteq\mathcal A\\1\le\lvert C\rvert\le m}}u(C).
\end{equation} For every \(C\), covered histories contribute zero regret while
uncovered histories each contribute between \(\delta\) and \(\Delta\)
before weighting. Consequently,

\begin{equation}
\delta U_m\le D_m\le\Delta U_m.
\end{equation}

When all rules are conditionally optimal the regret is identically zero.
More generally, a tolerance on regret defines a weighted covering
problem with graded costs; if each row has only two distinct costs
separated by a common positive gap, these bounds coincide. It is then
sufficient to determine the maximum covered probability mass at the
prescribed menu size.

When another reference observes the current state and has risk
\(R_{\mathrm{cur}}\le R_*\), the oracle-relative risk separates as

\begin{equation}
R_b-R_{\mathrm{cur}}=(R_*-R_{\mathrm{cur}})+D_{2^b}.
\end{equation}

The first term is the loss due to the historical information structure,
even without compression; the second is the additional compression
regret. No memory size achieves a tolerance below the first term.
Section 4 instantiates the two terms in a concrete coding problem.

\subsection{An equal-entropy family with exact risk
curves}\label{an-equal-entropy-family-with-exact-risk-curves}

We next use a concrete loss to show that the compatibility structure can
vary while row entropies and marginals are held fixed. Let \(n=6r\) for
an integer \(r\ge1\), take
\(\mathcal O=\mathcal I=\mathcal A=\{0,\ldots,n-1\}\), and draw \(O\)
uniformly. A decision specifies a state to exclude; the loss is one if
the excluded state equals the current state \(I\), zero otherwise. Thus
\(c(o,a)=\Pr(I=a\mid O=o)\).

Choose \(0<\alpha<1/n\) and set

\begin{equation}
\beta=\frac{1-3\alpha}{n-3}>\alpha.
\end{equation}

Construct two \(n\times n\) transition matrices \(P^{(X)}\) and
\(P^{(Y)}\). Each entry is \(\alpha\) at a designated minimum position
and \(\beta\) otherwise. Partition rows and columns into \(r\)
corresponding blocks of six. The minimum positions of each row are
restricted to its own six-column block, with indices interpreted within
that block:

\begin{itemize}
\tightlist
\item
  In \(P^{(X)}\), rows 0, 1, 2 have minima at columns \(\{0,1,2\}\) and
  rows 3, 4, 5 at \(\{3,4,5\}\).
\item
  In \(P^{(Y)}\), row \(i\) has minima at columns \(\{i,i+1,i+3\}\)
  modulo six.
\end{itemize}

The Y block is the known 3-regular 3-uniform hypergraph
\(Q_{3,2}\) of Henning and Yeo \cite{henning08,henning24}, under the
identification
\((x_0,y_0)=(0,3), (x_1,y_1)=(2,5), (x_2,y_2)=(1,4)\).
In the order
\(\{x_2,x_0,y_0\}\), \(\{y_2,x_0,y_0\}\),
\(\{x_0,x_1,y_1\}\), \(\{y_0,x_1,y_1\}\),
\(\{x_1,x_2,y_2\}\), \(\{y_1,x_2,y_2\}\),
the images are the minimum-position sets for Y rows
\(0,3,5,2,1,4\), respectively. X is the disjoint triple
construction with repeated edges.
The following result analyzes their probability embedding and
finite-menu performance.

Every row and column has exactly three entries equal to \(\alpha\).
Hence both matrices are positive and doubly stochastic, and their row
probabilities agree as multisets. Their conditional entropies are
exactly equal,

\begin{equation}
H(I\mid O)=-3\alpha\log_2\alpha-(n-3)\beta\log_2\beta.
\end{equation}

The marginals are uniform, so mutual information agrees, as do
all permutation-invariant statistics of corresponding rows (including
R\'enyi entropies of any fixed order). The channels are weakly symmetric:
the row entropy is constant and the uniform input attains the maximum
output entropy \(\log_2 n\). Both Shannon capacities equal
\[
\mathsf{C}_{\rm ch}=\log_2 n+
3\alpha\log_2\alpha+(n-3)\beta\log_2\beta.
\]
The full-history risk is \(\alpha\). Capacity equality here refers to
this two-level class; it is not asserted for the four-state matrices
in Section 6.

\textbf{Theorem 2 (equal-entropy separation for a growing family).} For
a menu of at most \(m\) excluded states, define \(V_X(m)\) and
\(V_Y(m)\) as the maximum numbers of histories with a conditionally
optimal action in the menu. For \(m\ge1\),

\begin{equation}
V_X(m)=\min(3m,6r),
\end{equation}

\begin{equation}
V_Y(m)=
\begin{cases}
3m,&m\le r,\\
3r+2(m-r),&r<m\le2r,\\
5r+(m-2r),&2r<m\le3r,\\
6r,&m\ge3r.
\end{cases}
\end{equation}

The optimal expected losses are

\begin{equation}
R^{(Z)}_b=\alpha+(\beta-\alpha)
\left(1-\frac{V_Z(2^b)}{6r}\right),\quad Z\in\{X,Y\}.
\end{equation}

In particular, for \(r=2^q\), where \(q\) is a nonnegative integer, and
every regret tolerance \(0\le t<(\beta-\alpha)/6\), the minimum budgets
for attaining risk at most \(\alpha+t\) are \(q+1\) bits for \(X\) and
\(q+2\) bits for \(Y\).

\textbf{Proof.} In each six-row block of \(X\), a single column covers
exactly three histories and a second column from the other triple covers
all six. Each block is independent for purposes of coverage because
minima never occur outside the block. This proves \(V_X(m)\).

For \(Y\), each column covers three rows. Any two columns share a row:
the nonzero modular differences realized by \(\{0,1,3\}\) include all
five nonzero residues modulo six. Thus two columns cover at most five
rows; columns 0 and 1 attain five. Columns 0, 2 and 4 cover all six. The
sequence of optimal coverage values for zero, one, two and three columns
within a block is therefore \(0,3,5,6\). Its increments are \(3,2,1\),
and further columns give no gain. Allocating columns across the
independent blocks in decreasing order of these increments maximizes
coverage; the displayed piecewise rule follows. Each covered row costs
\(\alpha\) and each uncovered row costs \(\beta\), giving the risk
expression.

For \(r=2^q\) and \(m=2r\), the \(X\) regret is zero and the \(Y\)
regret is \((\beta-\alpha)/6\). At \(m=r\) the \(X\) regret is
\((\beta-\alpha)/2\), and at \(m=4r\) the \(Y\) regret is zero.
Monotonicity in menu size gives the two stated minimum bit budgets,
including when \(q=0\). \(\square\)

\textbf{Corollary 1 (sharp zero-regret budget range in this
channel class).} Consider any positive \(n\)-by-\(n\) two-level
transition matrix with exactly three minimum entries in each row and
column and the same \(\alpha,\beta\) as above, with \(n=6r\).
Its optimal-action sets form a 3-uniform, 3-regular hypergraph
allowing repeated edges. Since an action covers three histories,
\(\tau\ge n/3\); the known regular-hypergraph bound
\cite[Theorem 8]{henning24} gives \(\tau\le n/2\).
The definition of a hypergraph in Section 1 of that work admits
a multiset of edges, so repeated minimum-position sets are allowed
in applying the bound. X and Y attain the two endpoints. At \(n=6\times2^q\), the sharp
zero-regret bit range is \(q+1\le B_0\le q+2\), where
\(B_0=\lceil\log_2\tau\rceil\). The one-bit separation at saturation
is extremal within this class. This is an information-theoretic
consequence of the known transversal bound, not a new hypergraph theorem.

For each finite \(n\), the positive-tolerance separation interval has width
\[
\frac{\beta-\alpha}{6}=\frac{1-n\alpha}{6(n-3)}=O(1/n).
\]
It is not a uniform absolute-tolerance interval as \(n\to\infty\).
In normalized units \(t/(\beta-\alpha)\), the interval is always
\([0,1/6)\). Figure 1
illustrates the minimum-position patterns and their coverage functions.
For example, at \(n=6\), \(\alpha=1/12\) and \(\beta=1/4\), the two-bit
representations reach \(\alpha\) in both processes; one bit attains
\(\alpha\) in \(X\) but \(\alpha+1/36\) in \(Y\).

\begin{figure}[!htbp]
\centering
\includegraphics[width=0.94\textwidth]{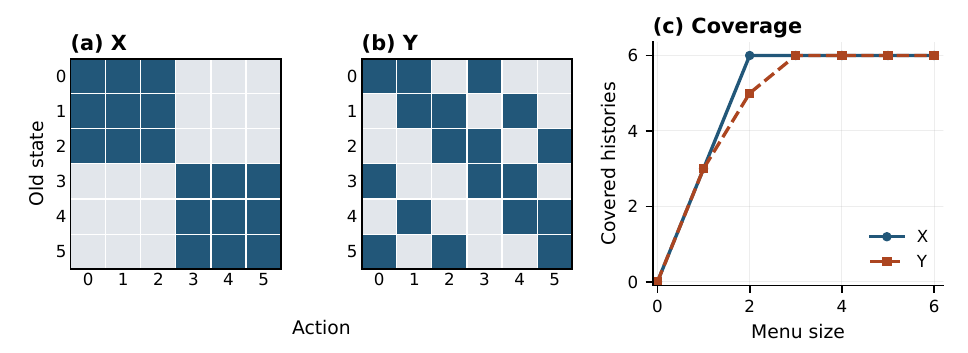}
\caption{Equal row probability multisets, unequal decision
compatibility for one six-state block. Dark cells identify the three
conditionally optimal actions in each row. The Y pattern is isomorphic
to the known \(Q_{3,2}\) hypergraph \cite{henning08,henning24}; panel (c)
gives the exact maximum coverage used in our channel embedding.
This explanatory diagram was plotted from the specified finite incidence
sets.}
\end{figure}

The same construction permits a varying age without changing the
conclusion about equality of row entropies. For \(U_n\) the uniform
\(n\times n\) matrix and \(0<a\le1\), the mixtures \(aP^{(Z)}+(1-a)U_n\)
have the same two-level structure, obtained by replacing
\(\alpha,\beta\) with \(a\alpha+(1-a)/n\) and \(a\beta+(1-a)/n\). The
hitting numbers stay fixed, while the regret tolerance interval scales
by \(a\). At \(a=0\) the two matrices coincide and the separation
vanishes.

\FloatBarrier
\section{A finite random-access coding
problem}\label{a-finite-random-access-coding-problem}

\subsection{Information structure and risk
references}\label{information-structure-and-risk-references}

A stored record may be compressed before its eventual query is
known, while a separate historical label selects one of several
admissible compression rules. The record's dependence structure can
therefore matter even when the uncertainty of the historical state is
unchanged. To isolate this mechanism, we use a synthetic,
finite-alphabet model, rather than assert an empirical distribution
for any particular storage system.

We realize the exclusion loss of Section 3.3 in this coding
architecture and identify the oracle-relative risk decomposition of
Section 3.2. Let \(O,I\in\mathcal I_4=\{0,1,2,3\}\) be the old and
current source states, with joint mass \(\mu(o,i)\). Write
\(w_o=\Pr(O=o)\) and \(p_j(o)=\Pr(I=j\mid O=o)\) when \(w_o>0\). The
random archive vector is denoted by \(\mathbf X\in\{0,1\}^4\) to
distinguish it from the source process labeled X. Let \(S\) be the
requested coordinate, independent of the other variables and uniform on
\(\mathcal I_4\).

A memory encoder \(f\) observes \(O\) and sends a fixed-length
\(b\)-bit label \(L=f(O)\) from an alphabet \(\mathcal L\) with
\(|\mathcal L|\le 2^b\). An archive encoder observes
\((\mathbf X,L)\) and sends a fixed-length three-bit message \(M\)
from an alphabet \(\mathcal M\) with \(|\mathcal M|\le8\), without access
to \(S\). A decoder observes \((L,M,S)\) and outputs a prediction of
\(X_S\), the coordinate of \(\mathbf X\) indexed by \(S\).
Unused messages are permitted; there is no additional side information
carried by variable message length. All rules are agreed in advance;
only the specified observations and messages are available.

With probability \(\rho\), the archive vector is generated from two
independent fair bits: the coordinate indexed by \(I\) receives one bit,
while the other three receive the second bit. With probability
\(1-\rho\), its four coordinates are independent fair bits. The mixture
selection and fair bits are independent of \((O,I)\), and
\(\rho\in[0,1]\). Risk is the probability of incorrect bit recovery.

There are two distinct references. The full-history reference reveals
\(O\) to the archive encoder and decoder, retaining the three-bit
archive constraint. The current-state oracle instead reveals \(I\) to
the same participants under that constraint. The archive and query law
conditioned on \(I\) does not depend on \(O\); thus observing \(I\) is
at least as informative for this task as observing \(O\). Denote the
optimum current-state success probability by \(K\) and its error by
\(R_{\mathrm{cur}}^{\mathrm{RA}}=1-K\). For \(b\) memory bits the
optimum random-access error is \(R_b^{\mathrm{RA}}\). The
oracle-relative excess and the minimum memory budget are

\begin{equation}
\ell_\mu(b)=R_b^{\mathrm{RA}}-R_{\mathrm{cur}}^{\mathrm{RA}},
\end{equation}

\begin{equation}
B_\mu(\epsilon)=\min\{b\in\mathbb Z_{\ge0}:\ell_\mu(b)\le\epsilon\}.
\end{equation}

The minimum of an empty feasible set is infinity.

\subsection{Decision rule as a reconstruction
set}\label{decision-rule-as-a-reconstruction-set}

The action in Section 3 is here a complete archive encoder/decoder rule
selected by \(L\). For a fixed label, each possible archive message
specifies a response to every query coordinate. Therefore its four
responses form a binary reconstruction word. At most eight such words
can be used. The archive encoder can choose the message whose
reconstruction word has the smallest Hamming distance to \(\mathbf X\),
because \(S\) is uniform and independent. A deterministic action is thus
represented without loss of optimality by a nonempty reconstruction set
\(A\subseteq\{0,1\}^4\) of size at most eight, with conditional risk

\begin{equation}
c_{\mathrm{RA}}(o,A)=
\frac{1}{4}\mathbb{E}\bigl[\min_{\mathbf z\in A}d_H(\mathbf X,\mathbf z)\mid O=o\bigr].
\end{equation}

The finite action family consists of all such reconstruction sets. A
\(b\)-bit label selects at most \(2^b\) sets; hence the general menu
optimization of Section 3 applies directly with the conditional costs
\(c_{\mathrm{RA}}\). In Section 5 we prove that only four canonical
reconstruction sets are needed: one for each excluded coordinate
\(j\in\mathcal I_4\). Their costs are an affine transformation of the
exclusion costs \(p_j(o)\). This establishes the exact relationship
rather than requiring the two problems to be identified by analogy.

\section{Exact characterization of the random-access
risk}\label{exact-characterization-of-the-random-access-risk}

\textbf{Proposition 1 (exact coding realization and oracle-relative
excess risk).} Under the assumptions in Section 4, define the exclusion
cost \(c_{\mathrm{ex}}(o,j)=p_j(o)\), with full-history risk and menu
regret

\begin{equation}
R_*^{\mathrm{ex}}=\sum_{o:w_o>0}w_o\min_{j\in\mathcal I_4}p_j(o),
\end{equation}

\begin{equation}
D_m^{\mathrm{ex}}=
\min_{\substack{C\subseteq\mathcal I_4\\1\le\lvert C\rvert\le m}}
\sum_{o:w_o>0}w_o
\left[\min_{j\in C}p_j(o)-\min_{j\in\mathcal I_4}p_j(o)\right].
\end{equation}

The random-access risk and its full-history decomposition are

\begin{equation}
R_b^{\mathrm{RA}}=\frac{1-\rho}{8}+
\frac{\rho}{8}\bigl(R_*^{\mathrm{ex}}+D_{2^b}^{\mathrm{ex}}\bigr),
\end{equation}

\begin{equation}
R_*^{\mathrm{RA}}-R_{\mathrm{cur}}^{\mathrm{RA}}=
\frac{\rho}{8}R_*^{\mathrm{ex}},
\qquad
D_{2^b}^{\mathrm{RA}}=\frac{\rho}{8}D_{2^b}^{\mathrm{ex}}.
\end{equation}

\begin{samepage}
In particular,

\begin{equation}
K=\frac{7+\rho}{8},
\end{equation}

\begin{equation}
\ell_\mu(b)=\frac{\rho}{8}
\min_{\substack{C\subseteq\mathcal I_4\\1\le\lvert C\rvert\le2^b}}
\sum_{o\in\mathcal I_4}\min_{j\in C}\mu(o,j).
\end{equation}
\end{samepage}

\begin{samepage}
\textbf{Proof.} Fix a label \(L=\lambda\) of positive probability and
write \(\bar p_i=\Pr(I=i\mid L=\lambda)\), distinct from the historical
posterior \(p_i(o)\). For any nonempty reconstruction set
\(A\subseteq\{0,1\}^4\) with \(\lvert A\rvert\le8\), let
\(d_A(\mathbf x)=\min_{\mathbf z\in A}d_H(\mathbf x,\mathbf z)\).
Write \(\mathbf 0,\mathbf 1\) for the all-zero and all-one words and
\(e_i\) for the unit word in coordinate \(i\). Define
\[
T(A)=\sum_{\mathbf x\in\{0,1\}^4}d_A(\mathbf x),\qquad
N_i(A)=d_A(\mathbf0)+d_A(\mathbf1)+d_A(e_i)+d_A(\mathbf1-e_i).
\]
\end{samepage}

\emph{Lower bound for an arbitrary set.} On the independent-bit
component, all sixteen words are equiprobable, so the conditional
error is \(T(A)/64\). At least eight words are omitted and their
distances are at least one; hence \(T(A)\ge8\).
On the shared-bit component, conditional on \(I=i\), the four words
\(\mathbf0,\mathbf1,e_i,\mathbf1-e_i\) are equiprobable. The
conditional error averaged over the group posterior is thus
\(\sum_i\bar p_iN_i(A)/16\). The union of these four-word supports
has ten distinct words, and at least two are omitted by \(A\).
Every omitted support word contributes at least one to
\(\sum_i N_i(A)\); consequently this sum is at least two. Since
all \(N_i(A)\) are nonnegative,
\[
\sum_i\bar p_iN_i(A)\ge\left(\min_i\bar p_i\right)\sum_iN_i(A)
\ge 2\min_i\bar p_i .
\]
Therefore every admissible reconstruction set has conditional
mixture error at least
\[
\frac{1-\rho}{8}+\frac{\rho}{8}\min_i\bar p_i.
\]
The argument permits zero posterior probabilities and
\(\rho=0\) or \(1\).

\emph{Four canonical sets attain the bound.} For each
\(j\in\mathcal I_4\), define
\[
A_j=\{\mathbf0,\mathbf1\}\cup
\{e_i,\mathbf1-e_i:i\in\mathcal I_4,\ i\ne j\}.
\]
Its eight omitted words are precisely \(e_j,\mathbf1-e_j\) and the
six words of Hamming weight two. The first two have distance one to
the corresponding constant word. For any omitted weight-two word,
at least one of its two nonzero coordinates is \(i\ne j\);
the retained word \(e_i\) is at distance one. Thus
\(T(A_j)=8\) and \(N_i(A_j)=2\mathbf 1\{i=j\}\).
It follows that the conditional mixture error of \(A_j\) is
\((1-\rho)/8+(\rho/8)\bar p_j\).
Choosing a minimizing \(j\) attains the arbitrary-set lower bound
for every group posterior. In particular, for any history \(o\),

\begin{equation}
c_{\mathrm{RA}}(o,A_j)=\frac{1-\rho}{8}+\frac{\rho}{8}p_j(o).
\end{equation}

For any historical encoding, an optimal reconstruction set for every
label can therefore be chosen from the same four canonical sets.
Replacing arbitrary sets by these conditional optima cannot worsen the
risk. Conversely every menu of canonical sets is feasible. The encoder
thus selects among at most \(2^b\) excluded coordinates; conditional on
\(O=o\), it chooses a member of that menu minimizing \(p_j(o)\).
Applying Section 3's finite menu formula yields the first displayed
identity. Independent randomization cannot improve average risk because
an optimum among deterministic maps suffices.

Given the historical state in full, each history may select its minimum
exclusion cost; this gives
\(R_*^{\mathrm{RA}}=(1-\rho)/8+(\rho/8)R_*^{\mathrm{ex}}\). Given the
current state, choose an excluded coordinate different from \(I\), so
the shared-component error is zero and
\(R_{\mathrm{cur}}^{\mathrm{RA}}=(1-\rho)/8\). Subtracting these
references and using \(w_o p_j(o)=\mu(o,j)\) proves the asserted
identities, including the expression for \(\ell_\mu(b)\). Histories of
zero probability contribute zero. \(\square\)

Proposition 1 shows that the oracle-relative excess is the sum of an
irreducible historical-information term and the menu-constrained
compression regret of Section 3, scaled by \(\rho/8\). The canonical
codebooks provide the bridge from the combinatorial structure to a
realizable archive code. The same proof allows any finite old-state alphabet \(\mathcal O\) while the current state remains four-valued, with the sum in (21) taken over \(\mathcal O\).

\subsection{Implications of the
characterization}\label{implications-of-the-characterization}

For a zero-bit label, \(C\) is a singleton and the sum reduces to the
smallest current-state marginal probability. When the marginal is
uniform over four states, the exact excess risk is \(\rho/32\). With a
two-bit label, the encoder can select a minimum-cost coordinate for each
old state independently, yielding \((\rho/8)\sum_o\min_j\mu(o,j)\).
Intermediate label sizes may impose a strictly larger cost.

Thus the relevant mathematical object is a constrained family of
compatible reconstruction decisions under the joint law. Even full
retention of the old state can be insufficient relative to the
current-state oracle: a greater representation budget cannot remove
uncertainty already present in the old-to-current transition.

\subsection{Stability with respect to model
perturbation}\label{stability-with-respect-to-model-perturbation}

Write the objective as \(\ell_\mu(b)=(\rho/8)\min_f\Pr_\mu[I=f(O)]\),
where \(f\) ranges over mappings with at most \(2^b\) distinct outputs.
For fixed \(\rho\), let
\(\eta=\operatorname{TV}(\mu,\nu)=\tfrac12\sum_{o,j}\lvert\mu(o,j)-\nu(o,j)\rvert\).
If the two joint laws have this distance, the probability of each such
event changes by at most \(\eta\). Applying this observation to
optimizers under both laws gives

\begin{equation}
\lvert\ell_\mu(b)-\ell_\nu(b)\rvert\le(\rho/8)\eta .
\end{equation}

The bound quantifies the margin available around a prescribed error
tolerance: if the perturbation bound is smaller than the distance
between the nominal risk and the threshold, the corresponding
feasibility decision is unchanged.

\section{Equal conditional entropy does not determine the
random-access memory
budget}\label{equal-conditional-entropy-does-not-determine-the-random-access-memory-budget}

\subsection{Construction}\label{construction}

Let the old state be uniform, and index both rows and columns by
\(\mathcal I_4\) in the order 0, 1, 2, 3. Take two first-step transition
matrices

\begin{equation}
P_X=\frac{1}{50}
\begin{bmatrix}
35&5&9&1\\
1&35&3&11\\
11&1&35&3\\
3&9&3&35
\end{bmatrix},\qquad
P_Y=\frac{1}{50}
\begin{bmatrix}
35&5&1&9\\
1&35&11&3\\
11&1&35&3\\
3&9&3&35
\end{bmatrix}.
\end{equation}

Every entry is positive, both matrices are doubly stochastic, and
corresponding rows differ only by permutation. For each subsequent
transition use the same \(4\times4\) row-stochastic matrix
\mbox{\(G=0.975\,\mathbf{I}_4+0.025\,U_4\)}, where \(\mathbf{I}_4\) is the
identity matrix and every entry of \(U_4\) equals \(1/4\). For process
\(Z\in\{X,Y\}\) and integer age \(k\ge1\), the row-stochastic transition
from old to current state is

\begin{equation}
P_{Z,k}=P_ZG^{k-1}=a_kP_Z+(1-a_k)U_4,\qquad a_k=0.975^{k-1}.
\end{equation}

The equality follows from \(P_ZU_4=U_4\), \(U_4^2=U_4\) and
\(G^0=\mathbf{I}_4\). The joint law at age \(k\) is
\(\mu_{Z,k}(o,j)=P_{Z,k}(o,j)/4\). Corresponding conditional rows still
differ only by a permutation. The old and current marginals are uniform;
hence the processes have equal \(H(I\mid O)\) and equal \(I(O;I)\) at
every age. These are time-inhomogeneous processes with the first step
governed by \(P_X\) or \(P_Y\) and all subsequent steps by the same
\(G\), not two homogeneous Markov kernels. In general the equality of
row entropies of two first-step kernels alone need not be preserved
under matrix powers; the common uniform-mixture transition is essential
to this construction.

\subsection{Exact separation}\label{exact-separation}

For one bit, the available set \(C\) contains at most two excluded
coordinates. The six coordinate-pair row-minimum sums of \(50P_X\) are
\((10,24,8,12,22,10)\) in the order 01, 02, 03, 12, 13, 23; for
\(50P_Y\) they are \((10,16,16,16,18,10)\). The corresponding minima
differ. With two bits the row-minimum sums are equal (6). With
\(\rho=0.8\), the one-bit first-step losses are 0.4000 and 0.5000
percentage points; the two-bit first-step losses are 0.3000 for both.

Write \(\ell_{Z,k}(b)=\ell_{\mu_{Z,k}}(b)\). Uniform mixing adds the
same amount to every cell of the joint law and scales the remainder, so
for \(Z\in\{X,Y\}\) the exact losses satisfy

\begin{equation}
\ell_{Z,k}(b)=a_k\ell_{Z,1}(b)+(1-a_k)\frac{\rho}{32}.
\end{equation}

At age two, both conditional entropies are 1.2770627156 bits, yet the
one-bit losses differ. Table 1 gives the exact comparison. At
\(\epsilon=0.005\), process X needs one bit and process Y needs two. The
separation holds more generally for every tolerance in the interval
\([\ell_{X,k}(1),\ell_{Y,k}(1))\) at any finite age \(k\) in the
construction. Both processes have the same two-bit loss, strictly below
the lower endpoint, and the zero-bit loss is strictly above the upper
endpoint. The interval has width \(0.001a_k\) in error probability, or
\(0.1a_k\) percentage points. At the fixed tolerance \(0.005\)
illustrated here, the minimum budgets are age dependent. Replacing
\(a_k\) by a continuous mixture parameter \(a\in[0,1]\) gives
one-bit X and Y errors \(0.025-0.021a\) and \(0.025-0.020a\),
respectively, and common two-bit error \(0.025-0.022a\).
Thus at \(\rho=0.8\) and \(\epsilon=0.005\) the budgets split
as one versus two bits precisely for \(a\in[20/21,1)\). This
contains \(a_2=0.975\) but does not imply separation at every age
for fixed absolute tolerance. The optimum at each age is computed
separately, not by one age-independent code.

\begin{table}[H]
\centering
\caption{Exact excess risk in percentage points (pp; age two; $\rho=0.8$).}
\small
\begin{tabular}{lrrrrc}
\toprule
Process & $H(I\mid O)$ (bits) & 0 bits & 1 bit & 2 bits & \shortstack{Min. bits\\at 0.5 pp} \\
\midrule
X & 1.277063 & 2.5000 & 0.4525 & 0.3550 & 1 \\
Y & 1.277063 & 2.5000 & 0.5500 & 0.3550 & 2 \\
\bottomrule
\end{tabular}
\end{table}

Table 2 and Figure 2 extend the comparison through age eight. At the
fixed tolerance of 0.5 pp both processes require one bit at age one,
split at age two, require two bits at ages three and four, and have no
feasible memory-only solution from age five onward, since even two bits
reveal the entire old state. The one-bit risk difference remains
strictly positive at each finite age but decays proportionally to
\(a_k\).

\begin{table}[H]
\centering
\caption{Exact excess error over successive ages (percentage points).}
\small
\begin{tabular}{crrrr}
\toprule
Age & X, 1 bit & Y, 1 bit & X, 2 bits & Y, 2 bits \\
\midrule
1 & 0.4000 & 0.5000 & 0.3000 & 0.3000 \\
2 & 0.4525 & 0.5500 & 0.3550 & 0.3550 \\
3 & 0.5037 & 0.5988 & 0.4086 & 0.4086 \\
4 & 0.5536 & 0.6463 & 0.4609 & 0.4609 \\
5 & 0.6023 & 0.6926 & 0.5119 & 0.5119 \\
6 & 0.6497 & 0.7378 & 0.5616 & 0.5616 \\
7 & 0.6960 & 0.7819 & 0.6100 & 0.6100 \\
8 & 0.7411 & 0.8248 & 0.6573 & 0.6573 \\
\bottomrule
\end{tabular}
\par\smallskip\begin{minipage}{0.98\linewidth}\footnotesize All entries follow the closed form and agree with the partition enumeration. Ages 1--5 are also verified by labeled-assignment enumeration.\end{minipage}
\end{table}

\begin{figure}[H]
\centering
\includegraphics[width=0.76\textwidth]{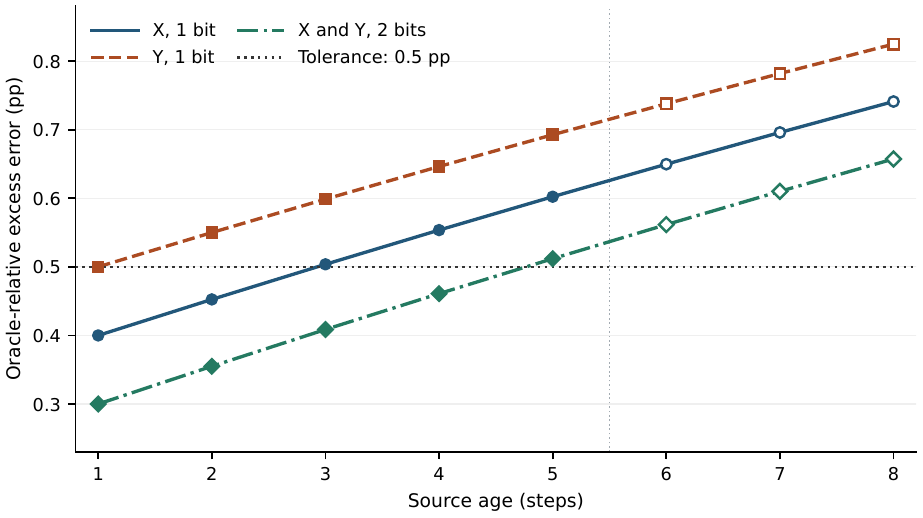}
\caption{Analytically computed oracle-relative excess risk as
a function of age. The 0.5 pp tolerance is shown as a horizontal dotted
line. Filled markers indicate ages 1--5, verified by both
enumeration methods; open markers indicate ages 6--8, verified
by partition enumeration. X and Y have
identical two-bit curves. The plot is derived from the exact
loss data.}
\end{figure}

At age two the one-bit X risk is 0.0475 pp below the tolerance and the Y
risk is 0.0500 pp above it. The stability inequality in Section 5.2
therefore guarantees the one-versus-two-bit separation under independent
total-variation perturbations of the two joint laws smaller than
0.00475, with \(\rho=0.8\) fixed. Such perturbations do not necessarily
preserve equal entropy; the bound concerns the persistence of the
memory-budget separation.

The risk separation arises because permutations within individual rows
preserve entropy but can change which low-probability coordinates are
jointly available to a group of histories. This is exactly the
action-compatibility mechanism of Theorem 1.

\section{Computational
verification}\label{computational-verification}

\subsection{Exhaustive evaluation of the four-state
model}\label{exhaustive-evaluation-of-the-four-state-model}

The archived table covers four positive source processes A, B, X
and Y, ages 1--8 and budgets 0--2. We compare the expression in
Proposition 1 with direct optimization over reconstruction sets.
For a nonempty subset of historical states, integrate the
independent-bit and shared-bit components into the sixteen-entry
unnormalized archive-word mass. Score each candidate reconstruction
set with the weighted nearest-word Hamming distance divided by four.
Adding words cannot worsen distortion, so it suffices to consider
all \(\binom{16}{8}=12{,}870\) eight-word sets.

The labeled-assignment method enumerates all assignments of the four
historical states to permitted labels for ages 1--5, totaling
\(4\times5\times3=60\) matched conditions. The partition-enumeration method
computes the loss of each of the 12,870 codebooks at each
historical state and enumerates all 15 unlabeled set partitions of
four states. For each partition with at most \(2^b\) blocks, the best
codebook is chosen separately in each block; the minimum over these
partitions gives the exact optimum with that budget. The program
uses integer-scaled masses and rational comparisons. This second
method does not invoke the exclusion formula to choose candidate
codebooks. It agrees exactly with all 96 analytical conditions,
including the 36 settings at ages 6--8. The auxiliary processes A and B are positive doubly
stochastic controls and are not asserted to have equal entropies at
all ages. Their age-specific matrices are supplied in the data rather
than inferred from the X/Y mixture law.

Table 3 reports the complete set of conditions.

\begin{table}[H]
\centering
\caption{Exact oracle-relative excess error for the full 96-condition archive (percentage points).}
\normalsize
\setlength{\tabcolsep}{6.0pt}
\begin{tabular}{crrrrrrrr}
\toprule
 & \multicolumn{2}{c}{A} & \multicolumn{2}{c}{B} & \multicolumn{2}{c}{X} & \multicolumn{2}{c}{Y} \\
\cmidrule(lr){2-3}\cmidrule(lr){4-5}\cmidrule(lr){6-7}\cmidrule(lr){8-9}
Age & 1 bit & 2 bits & 1 bit & 2 bits & 1 bit & 2 bits & 1 bit & 2 bits \\
\midrule
1 & 0.0500 & 0.0500 & 0.0500 & 0.0500 & 0.4000 & 0.3000 & 0.5000 & 0.3000 \\
2 & 0.5051 & 0.0990 & 0.0990 & 0.0990 & 0.4525 & 0.3550 & 0.5500 & 0.3550 \\
3 & 1.1095 & 0.3785 & 0.1470 & 0.1470 & 0.5037 & 0.4086 & 0.5988 & 0.4086 \\
4 & 1.6929 & 0.8376 & 0.1941 & 0.1941 & 0.5536 & 0.4609 & 0.6463 & 0.4609 \\
5 & 1.7247 & 1.3584 & 0.2402 & 0.2402 & 0.6023 & 0.5119 & 0.6926 & 0.5119 \\
6$^{\dagger}$ & 1.8650 & 1.8396 & 0.2854 & 0.2854 & 0.6497 & 0.5616 & 0.7378 & 0.5616 \\
7$^{\dagger}$ & 2.0548 & 1.8881 & 0.3297 & 0.3297 & 0.6960 & 0.6100 & 0.7819 & 0.6100 \\
8$^{\dagger}$ & 2.2395 & 1.9954 & 0.3731 & 0.3731 & 0.7411 & 0.6573 & 0.8248 & 0.6573 \\
\bottomrule
\end{tabular}
\par\smallskip\begin{minipage}{0.98\linewidth}\footnotesize The zero-bit loss is 2.5000 pp for all 32 source-age pairs. Partition enumeration covers all 96 conditions. The dagger ($\dagger$) marks ages 6--8 (36 conditions including zero-bit entries), evaluated by this method only. Labeled-assignment enumeration covers the 60 conditions at ages 1--5.\end{minipage}
\end{table}

The auxiliary process A exceeds the 0.5 pp tolerance even with two bits
by age four, whereas B remains below the tolerance with one bit through
age eight. For X and Y the shared two-bit curve exceeds 0.5 pp by age
five, as quantified in Section 6.2. These later-age analytical and exhaustive checks
are deterministic evaluations under the fixed model.

\subsection{Paired Monte Carlo
evaluation}\label{paired-monte-carlo-evaluation}

The second procedure samples the old and current states, archive vectors
and uniformly sampled query coordinates, and compares correct decoding
with the same-archive-budget oracle revealing the current state. This is
a numerical check of the four-state model, not a physical experiment.
The simulation archive contains X and Y at age two with all three memory
budgets; it does not contain equivalent sampled runs of every age or of
the auxiliary processes A and B.

The pseudorandom seeds are 27045000 through 27045023. The same base
random inputs are used across the paired conditions within each batch.
Each independent batch contains 65,536 base events; the 24 batches
therefore contain 1,572,864 base events in total, not six times that
number. We calculate the loss for a batch from the difference in correct
decoding counts divided by the sample count. The mean is computed across
batches and the approximate pointwise 95\% Student-\(t\) interval uses 23 degrees of
freedom.

The resulting estimates appear in Table 4.

\begin{table}[H]
\centering
\caption{All six sampled settings at age two (percentage points).}
\small
\begin{tabular}{lcrrc}
\toprule
Process & Memory (bits) & Exact & Simulation mean & Pointwise 95\% CI \\
\midrule
X & 0 & 2.5000 & 2.4818 & [2.4364, 2.5273] \\
X & 1 & 0.4525 & 0.4381 & [0.4133, 0.4630] \\
X & 2 & 0.3550 & 0.3407 & [0.3147, 0.3668] \\
Y & 0 & 2.5000 & 2.4809 & [2.4381, 2.5237] \\
Y & 1 & 0.5500 & 0.5414 & [0.5129, 0.5700] \\
Y & 2 & 0.3550 & 0.3415 & [0.3140, 0.3691] \\
\bottomrule
\end{tabular}
\end{table}

All six pointwise intervals contain their exact values. The X and Y
one-bit intervals lie on opposite sides of the 0.5 pp threshold; the
theoretical values, rather than the confidence intervals, determine
the required bits.

A direct comparison uses the paired batch design: for each budget,
subtract the X batch loss from the Y loss in the same batch, then
compute the mean difference and a pointwise paired Student-\(t\)
interval over the 24 differences. Table 5 reaggregates the archived
counts without adding independent samples.

\begin{table}[H]
\centering
\caption{Paired Y-minus-X difference at age two (percentage points).}
\small
\begin{tabular}{crrc}
\toprule
Memory (bits) & Exact difference & Mean paired difference & Pointwise 95\% CI \\
\midrule
0 & 0.00000 & $-0.00095$ & [$-0.00885$, 0.00694] \\
1 & 0.09750 & 0.10331 & [0.08041, 0.12622] \\
2 & 0.00000 & 0.00083 & [$-0.01317$, 0.01483] \\
\bottomrule
\end{tabular}
\end{table}

The one-bit paired interval is strictly positive and contains the
analytical difference of 0.0975 pp. The intervals for zero and two
bits contain zero, consistent with the exact equalities at those
budgets; they do not establish empirical equality. These approximate
pointwise intervals are not simultaneous confidence regions or
uncertainty about the analytical model. Simulation is supporting
numerical evidence, not a proof of the exact formula.

Fixed-seed replay (Python 3.12.16, NumPy 2.3.5) matches the SHA-256
digest of the 48 ordered historical event arrays and all 864 fields of
the 144 batch records. Hamming-distance ties are resolved in ascending
numerical word order.

\subsection{Reproducibility of the general finite
construction}\label{reproducibility-of-the-general-finite-construction}

All finite construction checks are deterministic and are detailed in the supplementary verification scripts. The archived batch records were replayed for cross-checking and did not add independent samples. Full scripts and logs are provided in the supplementary material.

\section{Discussion and
limitations}\label{discussion-and-limitations}

\subsection{Uncertainty, compatibility and information
loss}\label{uncertainty-compatibility-and-information-loss}

The constructions isolate the part of finite representation cost that
entropy cannot identify. Conditional row permutations preserve entropy
and the marginal distributions in our examples, yet may change the sets
of histories for which a common action is optimal. The hitting number
measures this compatibility at the full-history risk, and the weighted
coverage bounds quantify approximate preservation. Proposition 1
supplies a concrete coding interpretation: the optimal codebook choices
are excluded coordinates, so the code inherits the same conditional
decision structure.

At age two the irreducible oracle-relative error is 0.3550 pp in
both four-state processes. The one-bit compression regrets are
0.0975 pp for X and 0.1950 pp for Y, accounting for the entire
difference. At later ages the common irreducible error exceeds the
fixed tolerance, regardless of the available bits. Enlarging a label
alphabet can reduce compression regret; it cannot recover information
absent from the history. Improving the statistical information in the
history may instead lower that floor. Equal rowwise entropy thus
does not guarantee that the same finite alphabet can meet the same
expected-risk tolerance.

\subsection{Scope and limitations}\label{scope-and-limitations}

The results concern one-shot, finite-alphabet, fixed-length memory
under expected loss and a known joint law. They do not establish an
asymptotic block-coding rate region, a worst-case guarantee, or a
universal sufficiency measure. The hitting-set criterion follows
from the existing covering principle. The coverage bounds are exact
for two-level costs but may be loose with unequal regret gaps.
The sharp zero-regret memory range obtained using the regular
hypergraph bound applies to this two-level channel class. Theorem 2
concerns an abstract exclusion-cost task; only the four-state case
is realized here as the specified three-bit archive coding problem.

The coding derivation uses the specified binary mixture, uniform
independent query and shared historical label. Extension to other
archive sizes, query laws or dependent observations remains open
in this analysis. All numerical evaluations are synthetic, and the
Monte Carlo intervals quantify sampling variability for this specified
model, not external empirical validity. The deterministic seed replay
checks the archived aggregate counts and the event-array digest;
it does not constitute an independent or preregistered experiment. Robustness under total-variation
perturbations preserves the memory-budget separation within stated
margins; it need not preserve equality of conditional entropies.

\section{Conclusion}\label{conclusion}

The two-level channel constructions demonstrate that equal
conditional entropy, matching row and column probability multisets,
and equal Shannon capacity do not in general determine the finite
memory budget for the specified exclusion decision. Embedding known
extremal regular hypergraphs in a two-level probability class yields
the sharp saturation endpoints and explicit unequal finite-budget
risk curves. For the four-state conditional-mixture problem, a
fixed three-bit archive and a restricted shared historical label
give an exact affine exclusion-cost realization. The age-indexed
separation distinguishes irreducible uncertainty from compression
regret and is stable within an explicit total-variation margin.
Independent exact computation and archived paired simulation
support the specialized results. The conclusions concern one-shot,
fixed-length decision memory, not general source-coding rate regions.

\section*{Acknowledgments}

The author acknowledges the Jinan Key Laboratory of Cloud-Edge Collaborative Intelligence Technology Research at Shandong University of Science and Technology for providing experimental facilities, equipment, and computing resources.

\section*{Funding and competing interests}

No specific external grant supported this research.
The author declares no competing interests.

\section*{Author contributions}

\textbf{Guoqiang Ren:} Conceptualization, Methodology, Formal analysis, Writing -- original draft, Writing -- review \& editing.

\section*{Data and code availability}\label{data-and-code-availability}

The research package contains the conditional transition matrices,
exact rational losses, archived batch counts, labeled-assignment and
unlabeled-partition verifiers, and paired-difference reaggregation code.
The two enumeration methods cover 60 and 96 conditions, respectively;
the paired statistics use the 24 historical batches. The package includes
the fixed-seed replay, tested environment, and historical event-array digest;
the raw NPZ and complete project code are not redistributed. The exact results do not depend on simulation.
The data and verification code, including the fixed-seed replay, are openly archived on Zenodo, version 1.1.0~\cite{ren2026dataset}: \url{https://doi.org/10.5281/zenodo.25658523}. Data and documentation are licensed under CC BY 4.0 and software under MIT, as specified in the archive. From the extracted archive, run \texttt{python verify\_independent\_partitions.py}, \texttt{python verify\_paired\_differences.py}, and \texttt{python replay\_mc.py} to reproduce the exact subset enumeration, paired statistics, and fixed-seed event replay, respectively.

\section*{Declaration of generative AI and AI-assisted technologies in the manuscript preparation process}

During the preparation of this work, the author used OpenAI ChatGPT to
assist with language editing, literature screening, mathematical reasoning,
formatting, and verification and figure-plotting code. After using this tool,
the author reviewed and edited the content as needed and takes full
responsibility for the content of the publication.

\begingroup
\fontsize{9.5}{11.5}\selectfont
\setlength{\parskip}{1.5pt}\raggedright

\endgroup
\end{document}